\documentclass[amsmath,amssymb, aps,pra,twocolumn,superscriptaddress,nofootinbib,showkeys,a4paper]{revtex4-2}

\usepackage{orcidlink}
\usepackage{datetime}
\usepackage{cancel}
\usepackage{graphicx}
\newcommand{\idx}{\tilde n}
\newcommand{\ii}{\mathrm{i}}
\newcommand{\epsr}{\varepsilon_\mathrm{r}}
\newcommand{\mur}{\mu_\mathrm{r}}
\newcommand{\Da}{D_\ell^{(a)}}
\newcommand{\Na}{N_\ell^{(a)}}
\newcommand{\Db}{D_\ell^{(b)}}
\newcommand{\Nb}{N_\ell^{(b)}}
\newcommand{\zhankel}{z_{\ell,\xi}}
\newcommand{\zbessel}{z_{\ell,\psi}}
\newcommand{\Dap}{D_\ell^{(a)\prime}}
\newcommand{\Dbp}{D_\ell^{(b)\prime}}
\newcommand{\Dbpp}{D_\ell^{(b)\prime\prime}}
\newcommand{\didx}{\delta\mkern-1mu\tilde n}
\newcommand{\Hm}{H_m^{(1)}}
\newcommand{\Hmp}{H_m^{(1)\prime}}
\newcommand{\Dmb}{D_m^{(b)}}
\newcommand{\Dmbp}{D_m^{(b)\prime}}
\newcommand{\Hmpp}{H_m^{(1)\prime\prime}}
\newcommand{\Dmbpp}{D_m^{(b)\prime\prime}}
\newcommand{\Dmbppp}{D_m^{(b)\prime\prime\prime}}

\begin{document}\title{Exceptional Mie Scattering by Dielectric Spheres}\author{Jan David Fischbach\orcidlink{0009-0003-8765-8920}
}\email{fischbach@kit.edu}
\affiliation{Institute of Nanotechnology, Karlsruhe Institute of Technology (KIT), Hermann-von-Helmholtz-Platz 1, 76344 Eggenstein-Leopoldshafen, Germany}\author{Julius T. Gohsrich\orcidlink{0000-0001-6725-2171}
}\affiliation{Max Planck Institute for the Science of Light, Staudtstraße 2, 91058 Erlangen, Germany}\affiliation{Department of Physics, Friedrich-Alexander-Universität Erlangen-Nürnberg, Staudtstraße 7, 91058 Erlangen, Germany}\author{Julius Kullig}\affiliation{Otto von Guericke University Magdeburg, Faculty of Natural Sciences, Institute of Physics, Universitätsplatz 2, 39106 Magdeburg, Germany}\author{Anton Montag\orcidlink{0009-0003-3131-1522}
}\affiliation{Max Planck Institute for the Science of Light, Staudtstraße 2, 91058 Erlangen, Germany}\affiliation{Department of Physics, Friedrich-Alexander-Universität Erlangen-Nürnberg, Staudtstraße 7, 91058 Erlangen, Germany}\author{Felix Binkowski\orcidlink{0000-0002-4728-8887}
}\affiliation{Zuse Institute Berlin, Takustraße 7, 14195 Berlin, Germany}\author{Sven Burger\orcidlink{0000-0002-3140-5380}
}\affiliation{Zuse Institute Berlin, Takustraße 7, 14195 Berlin, Germany}\affiliation{JCMwave GmbH, Bolivarallee 22, 14050 Berlin, Germany}\author{Carsten Rockstuhl\orcidlink{0000-0002-5868-0526}
}\affiliation{Institute of Nanotechnology, Karlsruhe Institute of Technology (KIT), Hermann-von-Helmholtz-Platz 1, 76344 Eggenstein-Leopoldshafen, Germany}\affiliation{Institute of Theoretical Solid-State Physics, Karlsruhe Institute of Technology (KIT), Kaiserstraße 12, 76131 Karlsruhe, Germany}\author{Jan Wiersig\orcidlink{0000-0003-2764-1660}
}\affiliation{Otto von Guericke University Magdeburg, Faculty of Natural Sciences, Institute of Physics, Universitätsplatz 2, 39106 Magdeburg, Germany}\newdate{articleDate}{17}{12}{2026}
\date{\displaydate{articleDate}}
\begin{abstract}
At exceptional points (EPs), eigenfrequencies and eigenfields coalesce, enabling a topological permutation of resonances upon encircling the EP. However, tuning a system into a higher-order EP usually requires the careful adjustment of many parameters. Here, we show that the Mie resonances of a homogeneous non-magnetic dielectric sphere support infinitely many third-order EPs, each reached by tuning only two real-valued parameters: the real and imaginary parts of a locally non-dispersive refractive index. These EP3s form when a root of the spherical Bessel function, which describes the internal field, and a root of the spherical Hankel function, which describes the external field, coincide at the surface of the sphere. The spherical symmetry enables an analytical treatment of the conditions for an EP3, the corresponding eigenfields and the coalescing eigenfrequencies. Tracking the resonances close to such an EP3 confirms the characteristic cube-root splitting of the eigenfrequencies and the three-fold permutation of the resonances upon encircling the EP3.
\end{abstract}
\maketitle

\let\origfigure\figure
\def\figure[#1]{\gdef\figure[##1]{\origfigure[tb]}\origfigure[b]}
\let\origcitep\citep
\protected\def\citep{\ifdim\lastskip>0pt\unskip~\fi\origcitep}
\newif\ifconsecdisplay
\everydisplay\expandafter{\the\everydisplay\ifconsecdisplay\abovedisplayskip=0pt\relax\abovedisplayshortskip=0pt\relax\global\consecdisplayfalse\fi}
\let\origequation\equation
\def\equation{\ifhmode\ifnum\lastnodetype=-1 \global\consecdisplaytrue\fi\fi\origequation}
\section{Introduction}

Exceptional points (EPs) are a striking feature of non-Hermitian physics, denoting configurations at which not only the eigenvalues but also the eigenvectors of a system coalesce \citep{katoPerturbationTheoryLinear1995, berryPhysicsNonhermitianDegeneracies2004, el-ganainyNonHermitianPhysicsPT2018}. This joint coalescence sets EPs apart from the diabolic degeneracies common to Hermitian systems and imparts a distinctive topological structure: encircling an EP in parameter space permutes the associated eigenvectors \citep{dembowskiExperimentalObservationTopological2001, dopplerDynamicallyEncirclingExceptional2016, xuTopologicalEnergyTransfer2016}. This permutation of eigenvectors becomes increasingly rich in the presence of multiple \citep{ryuAnalysisMultipleExceptional2012, guriaResolvingTopologyEncircling2024} or higher-order EPs \citep{demangeSignaturesThreeCoalescing2012, patilMeasuringKnotNonHermitian2022}, where three or more eigenvectors coalesce. That on its own constitutes a strong motivation to identify systems that sustain such higher-order EPs.

Beyond this fundamental interest, EPs have been shown to unlock a range of exotic phenomena in lasers, like lasers switching off as the pump power is increased \citep{liertzerPumpInducedExceptionalPoints2012}, unidirectional emission from whispering-gallery-mode lasers \citep{pengChiralModesDirectional2016}, and lower-Q modes reaching the lasing threshold first as the pump is switched on \citep{kulligExceptionalPointsLasing2025}. Moreover, EPs have been pursued as a route to enhanced sensing, since the eigenvalue splitting induced by a small perturbation scales with the $N^\mathrm{th}$ root of the perturbation strength at an $N^\mathrm{th}$-order EP (EP$N$), promising a response far steeper than that of a simple resonance \citep{hodaeiEnhancedSensitivityHigherorder2017, chenExceptionalPointsEnhance2017, chenGeneralizedParityTime2018}. However, it is worth mentioning that this promise has been thoroughly debated, as the same non-Hermitian degeneracy that amplifies the signal may also amplify the noise, so that the resulting gain in measurement precision is more subtle than the bare eigenvalue splitting suggests \citep{langbeinNoExceptionalPrecision2018, lauFundamentalLimitsNonreciprocal2018, andersonClarificationExceptionalPointContribution2023, wiersigFundamentalLimitsNonHermitian2026}.

\begin{figure}[!htbp]
\centering
\includegraphics[width=1\linewidth]{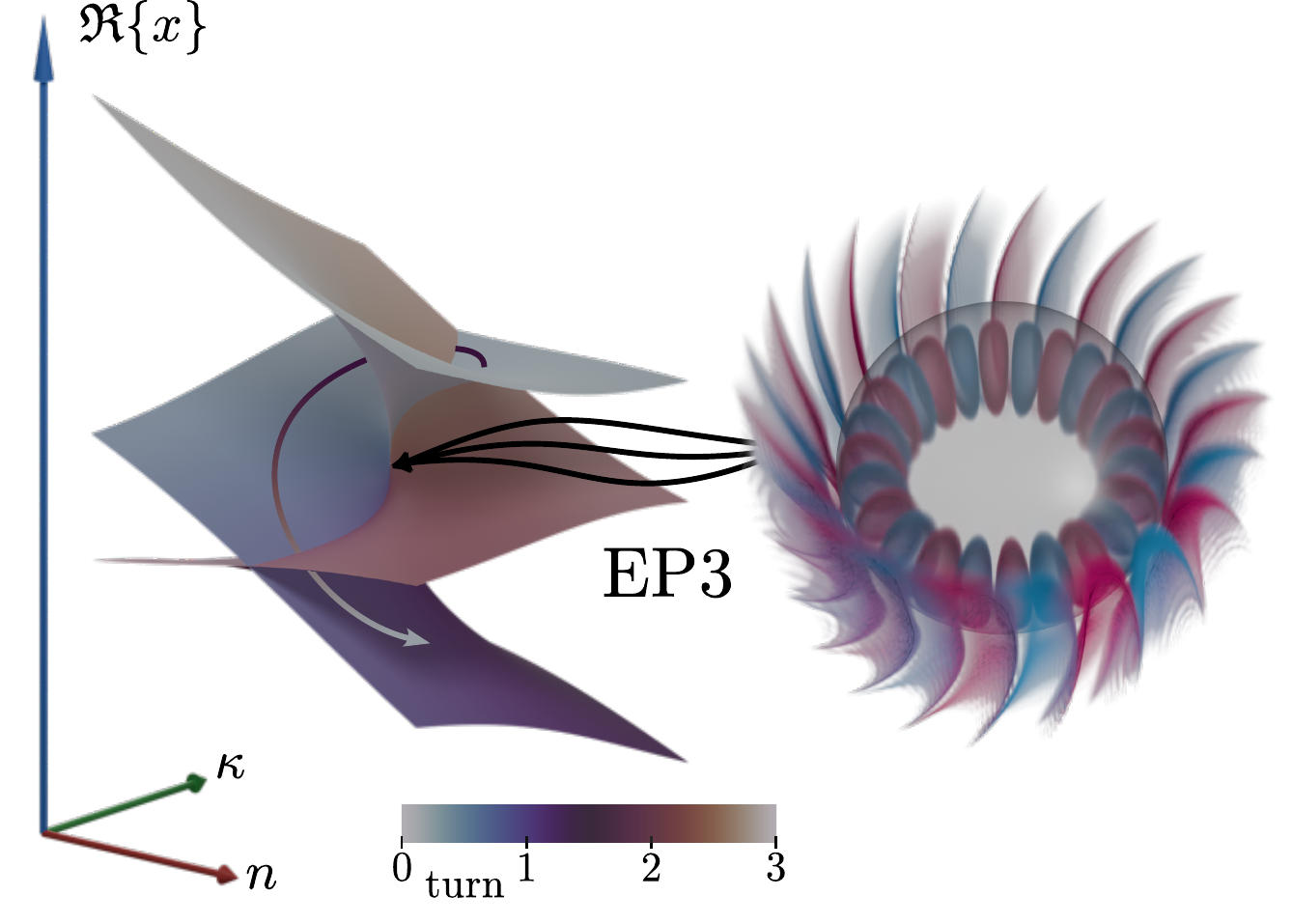}
\caption[]{Third-order EP (EP3) in the resonance spectrum of a lossy dielectric sphere. For a non-magnetic sphere with refractive index $\idx = n+\ii \kappa\approx1.536+0.507\ii$, three eigenfrequencies and the corresponding eigenfields coalesce at the size parameter $x=kR\approx10.124 -3.343 \ii$ ($\ell = 12$). In the remainder of this work, we analytically derive the conditions for such coalescence as well as the corresponding eigenfrequencies and eigenfields.}
\label{fig-intro}
\end{figure}


The same sensitivity to perturbations also makes EPs difficult to treat numerically, since even the tiniest errors intrinsic to any numerical solver typically lift the degeneracy. Eigensolvers therefore generically resolve only near-degenerate eigenvalues close to an EP rather than the coalescence itself \citep{zengSensitivityComputationDefective2016, binkowskiComputingEigenfrequencySensitivities2024}. Experimental realizations, which range from coupled waveguides \citep{decorteChiralMaterialsControl2024} and active metamaterials \citep{vaianellaStrongCouplingExceptional2018} to electronic circuits \citep{chenGeneralizedParityTime2018}, are equally demanding, since every additional parameter that has to be tuned into the EP adds to the complexity of the setup. Both aspects call for simple geometries that host higher-order EPs with only few tunable parameters. A system that admits a fully analytical treatment moreover sidesteps the numerical difficulty, making the behavior exactly at and arbitrarily close to the EP equally accessible.

Here, we study EPs in lossy homogeneous dielectric spheres, whose high degree of symmetry admits an analytical description of the coalescing eigenfrequencies and -fields, unlike Mie resonators that are deformed to couple their resonances \citep{rybinHighQSupercavityModes2017, bulgakovExceptionalPointsDielectric2021, canosvaleroBianisotropicExceptionalPoints2024, zhangNonHermitianSingularitiesScattering2025}. Extraordinarily, for non-magnetic non-dispersive spheres, the structure of the Mie coefficients gives rise to an entire family of EP3s, each of which is reached by tuning only two real-valued parameters: the real and imaginary parts of the refractive index. The same mechanism applies to similar highly symmetric systems including infinite dielectric cylinders and acoustic resonances in spheres whose mass density matches that of the embedding, as we will discuss in dedicated appendices.

To explore these analytically tractable higher-order EPs, we first motivate an equivalence of EPs to higher-order poles of the Mie coefficients, from which we derive the coalescence conditions. Interestingly, we find that in non-dispersive non-magnetic spheres the transverse electric (TE) resonances exclusively and automatically form third-order EPs. The transverse magnetic (TM) resonances of a non-magnetic sphere do not share these EP3s, in contrast. Further, we obtain analytical expressions for the corresponding eigenfrequencies and eigenfields. These findings are confirmed numerically, showing the predicted cube-root eigenfrequency splitting and the three-fold permutation upon encircling an EP3 (see artistic representation in Figure~\ref{fig-intro}). Lastly, we discuss the effect of material dispersion and mitigation strategies. The cylindrical and acoustic analogues of the presented spherical electromagnetic case are treated in Appendices~\ref{app-cylinder} and~\ref{app-acoustic}. There, we also turn to magnetic spheres, which clarifies the origin of the reduced codimension of the EPs observed in non-magnetic spheres, that is, the reduced number of real parameters that have to be tuned to reach them.

\section{Derivation}

Exceptional points are special eigenvalue degeneracies of non-Hermitian operators. Coalescing eigenvectors lead to a phenomenon called self-orthogonality: their norm, defined through a bilinear form, vanishes at the EP \citep{moiseyevNonHermitianQuantumMechanics2011, fritzscheUnveilingSelforthogonalityExceptional2026}. The electromagnetic resonances (commonly called resonant states, quasinormal modes, natural modes, or decaying modes) of an open, lossy system, whose eigenvalues and eigenvectors we refer to as eigenfrequencies and eigenfields, can typically be used to expand the Green's dyadic over its resonance poles, given an appropriate normalization \citep{muljarovBrillouinWignerPerturbationTheory2011, sauvanNormalizationOrthogonalityCompleteness2022}. As the system approaches an EP, the norms of the coalescing eigenvectors vanish and the residues of the corresponding simple poles diverge. At the EP itself, the pole structure changes. Whenever $N$ eigenvectors of a non-Hermitian operator coalesce, the $N$ neighboring simple poles of its resolvent merge into a single pole of order $N$ \citep{katoPerturbationTheoryLinear1995}. This formation of higher-order poles was discussed explicitly for the Green's functions of open quantum and photonic systems at EPs \citep{hernandezDegeneracyResonancesDouble2000, heissTimeBehaviourSpectral2010, heissPhysicsExceptionalPoints2012}.

The equivalence between EPs and higher-order poles of the Green's dyadic carries over directly to the scattering matrix, since both share the same singularities and their residues are closely related \citep{alpeggianiQuasinormalModeExpansionScattering2017, weissHowCalculatePole2018, benzaouiaQuasinormalModeTheory2021, bothResonantStatesTheir2022, karavaevUnifiedViewpointOptical2026, fischbachPoleExpansionTMatrixBased2026}. For a homogeneous isotropic sphere, the scattering matrix is diagonal in the basis of multipoles with well-defined parity. The diagonal entries are analytically determined via the so called Mie coefficients $a_\ell(x)$ and $b_\ell(x)$, which relate incident and scattered waves \citep{bohrenAbsorptionScatteringLight1998}. An EP in the spectrum of the sphere thus results in a higher-order pole of a Mie coefficient. Below, we use this relation to determine the EP conditions for dielectric spheres analytically.

\subsection{Poles of Mie Coefficients}

For a sphere with relative permittivity $\epsr$ and relative permeability $\mur$ (both relative to the embedding), the Mie coefficients read (Eq. 4.53 of Ref. \citep{bohrenAbsorptionScatteringLight1998}, recast in terms of Riccati-Bessel and -Hankel functions $\psi_\ell(z)$ and $\xi_\ell(z)$)
\begin{equation}
\label{eq-mie-a}
a_\ell(x)=\frac{\idx\psi_\ell(\idx x)\psi_\ell'(x)\mkern-3mu-\mkern-3mu\mur\psi_\ell(x)\psi_\ell'(\idx x)}
{\idx\psi_\ell(\idx x)\xi_\ell'(x)\mkern-3mu-\mkern-3mu\mur\xi_\ell(x)\psi_\ell'(\idx x)}\mkern-3mu=:\mkern-3mu\frac{\Na(x)}{\Da(x)},
\end{equation}
\begin{equation}
\label{eq-mie-b}
b_\ell(x)=\frac{\mur\psi_\ell(\idx x)\psi_\ell'(x)\mkern-3mu-\mkern-3mu\idx\psi_\ell(x)\psi_\ell'(\idx x)}
{\mur\psi_\ell(\idx x)\xi_\ell'(x)\mkern-3mu-\mkern-3mu\idx\xi_\ell(x)\psi_\ell'(\idx x)}\mkern-3mu=:\mkern-3mu\frac{\Nb(x)}{\Db(x)},
\end{equation}
with the relative refractive index $\idx=\sqrt{\epsr}\sqrt{\mur}=n+\ii\kappa$, where $\kappa>0$ characterizes dissipative materials in the $e^{ -\ii \omega t}$ phasor convention used here. The size parameter $x = k R$ is a dimensionless complex frequency, determined by the radius of the sphere $R$ and the wavenumber in the embedding $k = \omega / c$, which corresponds to the angular frequency $\omega$ scaled by the speed of light in the embedding $c$. For a fixed radius $R$, the size parameter $x$ serves as a frequency variable encapsulating the scale invariance of Maxwell's equations. The TM ($a_\ell(x)$) and TE ($b_\ell(x)$) Mie coefficients are related by electromagnetic duality \citep{fernandez-corbatonHelicityDualitySymmetry2015}. In particular, the TM resonances of a sphere with $(\epsr,\mur)$ coincide with the TE resonances of a sphere with $(\mur,\epsr)$.

The Riccati-Bessel and Riccati-Hankel functions, $\psi_\ell(z) = z j_\ell(z)$ and $\xi_\ell(z) = z h_\ell^{(1)}(z)$, are built from the spherical Bessel function $j_\ell(z)$ and the spherical Hankel function of the first kind $h_\ell^{(1)}(z)$. Their degree $\ell$ is the total angular momentum quantum number. The angular dependence of the multipoles is given by the vector spherical harmonics (VSHs) of degree $\ell$ and order $m$, where $m$ is the $z$-projected angular momentum quantum number.
The resonances of different $m= -\ell,...,\ell$ are symmetry-degenerate, forming a high-order diabolic point. Introducing perturbations to the spherical symmetry \citep{lobanovResonantstateExpansionThreedimensional2018, yanShapeDeformationNanoresonator2020, gohsrichPerturbationTheoryNearly2021} provides a possible pathway to force the coalescence of multiple eigenfields originating from such a diabolic point \citep{netherwoodExceptionalPointsPerturbed2024}. In this work, however, the spherical symmetry stays unbroken.


Higher-order poles of Eqs. (\ref{eq-mie-a}) and (\ref{eq-mie-b}) occur at higher-order roots of the denominators, given a non-zero numerator.\footnote{For example, in case of the TE EP3s derived below, $\psi_\ell(\idx x)=0$ reduces the numerator to $\Nb(\zhankel)= -\idx\,\psi_\ell(\zhankel)\,\psi_\ell'(\zbessel)$. Both factors are non-zero: $\psi_\ell'(\zbessel)\neq0$ as non-trivial roots of the Ricatti-Bessel function are simple, and $\psi_\ell(\zhankel)\neq0$, since $\zhankel$ is complex-valued and all roots of the Riccati-Bessel function are on the real axis.} Throughout this work, we assume non-magnetic spheres, i.e., $\mu_r=1$, unless noted otherwise. Let us first consider the TM Mie coefficients $a_\ell$ of such a non-magnetic dielectric sphere. Differentiating the denominator $\Da(x)$ with respect to $x$, one finds:
\begin{equation}
\label{eq-den-d-a}
\begin{aligned}
\Dap(x) & = (\idx^2-1)\psi_\ell'(\idx x)\xi_\ell'(x) \\ & \; + \idx\bigl[\psi_\ell(\idx x)\,\xi_\ell''(x) - \xi_\ell(x)\,\psi_\ell''(\idx x)\bigr] \, .
\end{aligned}
\end{equation}
Both $\psi_\ell(z)$ and $\xi_\ell(z)$ solve the Riccati-Bessel equation (Eq. 10.3.1 of Ref. \citep{abramowitz1964}):
\begin{equation}
u''(z)+\left(1-\frac{\nu}{z^2}\right)u(z)=0 \, ,
\qquad
\nu=\ell(\ell+1) \, .
\end{equation}
Substituting $\psi_\ell''(\idx x)$ and $\xi_\ell''(x)$ into the bracketed term in Eq. (\ref{eq-den-d-a}) yields
\begin{equation}
\Dap(x) = (\idx^2-1)\left[\psi_\ell'(\idx x)\xi_\ell'(x) + \frac{\nu}{\idx x^2}\xi_\ell(x)\psi_\ell(\idx x)\right] \, .
\end{equation}
A root of $\Da(x)=0$ is of higher order if and only if $\Dap(x)=0$. These two coupled complex equations can be solved with the two complex variables at hand ($\idx$ and $x$). Thus, tuning the real and imaginary parts of the refractive index $\idx$ allows steering $a_\ell(x)$ into a second-order pole corresponding to an EP2. This behavior aligns with the expected $2N -2$ independent real parameters needed to steer any system into an $N^\mathrm{th}$-order EP \citep{mandalSymmetryHigherOrderExceptional2021}.

%
%
%

The TE Mie coefficient $b_\ell(x)$ hosts richer phenomena. We apply the same approach as above. The TE denominator and its derivative read
\begin{equation}
\label{eq-den-b}
\Db(x) = \psi_\ell(\idx x)\xi_\ell'(x) - \idx \xi_\ell(x)\psi_\ell'(\idx x) \, ,
\end{equation}
and
\begin{equation}
\label{eq-den-b-prime}
\Dbp(x) = \psi_\ell(\idx x)\,\xi_\ell''(x) - \idx^2\xi_\ell(x)\,\psi_\ell''(\idx x) \, .
\end{equation}
Now, substituting the Riccati-Bessel equation yields:
\begin{equation}
\label{eq-den-d-b}
\Dbp(x)=(\idx^2-1)\,\xi_\ell(x)\,\psi_\ell(\idx x) \, .
\end{equation}
A given root of $\Db(x)$ is of higher order if and only if $\Dbp(x)=0$, which for $\idx^2\neq 1$ implies
\begin{equation}
\psi_\ell(\idx x)=0
\quad\textbf{or}\quad
\xi_\ell(x)=0 \, .
\end{equation}

\begin{figure}[!htbp]
\centering
\includegraphics[width=1\linewidth]{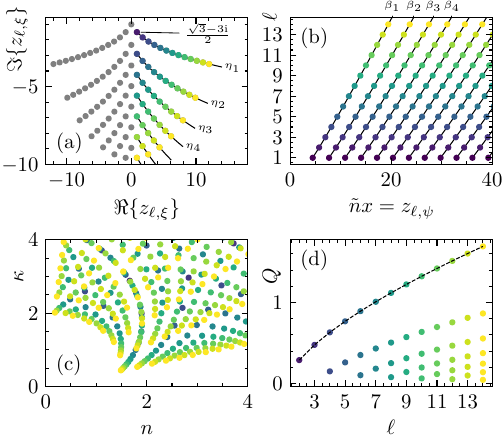}
\caption[]{(a) Roots $\zhankel$ of the Riccati-Hankel function for different $\ell$ (panel (b) serves as a colorbar). According to Eq. (\ref{eq-both}), the EP condition demands size parameters $x = \zhankel$. (b) Roots $\zbessel$ of the Riccati-Bessel function, which are all real-valued, for different $\ell$. The roots were evaluated using the Python library \texttt{mpmath}. (c) Relative refractive indices $\idx = n + \ii \kappa = \zbessel/\zhankel$ at which EPs form. (d) Quality factors determined from the roots $\zhankel$ of the Riccati-Hankel function for different $\ell$. As a guide to the eye, the highest quality factors per $\ell$ ($\eta_1$) are connected by a dashed line.}
\label{fig-locations}
\end{figure}

Both the Riccati-Hankel and -Bessel functions have suitable roots $\xi_\ell(\zhankel) = 0$ and $\psi_\ell(\zbessel) = 0$ (see Figure~\ref{fig-locations}a and Figure~\ref{fig-locations}b, respectively). We enumerate the roots starting from the Hankel root with the least negative imaginary part and starting from the smallest (real-valued) Bessel root, labeling the families of roots $\zhankel \in \eta_{i}$ and $\zbessel \in \beta_{i}$, respectively. Going back to the pole condition $\Db(x)=0$ with $\Db(x)$ from Eq. (\ref{eq-den-b}), we find that both conditions must hold simultaneously
\begin{equation}
\label{eq-both}
\psi_\ell(\idx x)=0
\quad\textbf{and}\quad
\xi_\ell(x)=0 \, ,
\end{equation}
as all non-trivial roots of $\psi_\ell(\idx x)=0$ and $\xi_\ell(x)=0$ are simple.

The roots of $\xi_\ell(x)$ are fixed by the Riccati-Hankel function. The roots of $\psi_\ell(\idx x)$, on the other hand, can be freely adjusted by $\idx$, letting us once again steer the system into EPs. Note how, in contrast to $a_\ell(x)$, the two conditions decouple completely, as any pair of roots of $\xi_\ell(x)$ and $\psi_\ell(\idx x)$ can be combined via $\idx = \zbessel/\zhankel$, as shown in Figure~\ref{fig-locations}c.

\subsection{Third-Order Exceptional Points}\label{sec-ep3}

Let us proceed to the most surprising property of the family of TE EPs introduced above. The second derivative of $\Db(x)$ reads
\begin{equation}
\Dbpp(x)=(\idx^2-1)\bigl[\xi_\ell'(x)\psi_\ell(\idx x)+\idx\xi_\ell(x)\psi_\ell'(\idx x)\bigr] \, .
\end{equation}
Since both $\psi_\ell(\idx x)=0 \text{ and } \xi_\ell(x)=0$, both summands vanish, i.e., $\Dbpp(x)=0$. Therefore, not only two but three resonances coalesce: the EP is at least of order 3. The EPs' order is limited to 3 because $D_\ell^{(b)\prime\prime\prime}(x)$ contains the term $2\idx(\idx^2 -1)\xi_\ell'(x)\psi_\ell'(\idx x)$, which cannot vanish when Eq. (\ref{eq-both}) holds. Hence, all EPs of TE resonances are of third order.

These EP3s are reached by tuning the two real parameters of $\idx=n+\ii \kappa$, whereas an EP3 generically requires four \citep{mandalSymmetryHigherOrderExceptional2021}. The reduced codimension does not originate from any of the symmetries or similarities conventionally associated with a reduction in EP codimension \citep{montagSymmetryinducedHigherorderExceptional2024, montagEssentialImplicationsSimilarities2024}, as discussed in Appendix~\ref{app-magnetic}. Instead, understanding the reduced codimension observed here requires a shift in perspective. Equation (\ref{eq-mie-b}) shows that the underlying material parameters of the sphere are $\epsr$ and $\mur$, i.e., four real parameters. Fixing $\mur=1$ fixes two real parameters, which is a fine-tuning of the system. Within the resulting non-magnetic parameter subspace, all EP3s are located at isolated points. As discussed above, the TE multipoles of non-magnetic spheres host no EP2s at all, and in particular no lines of EP2s emanate from the EP3s. A small loop around an EP3 within the non-magnetic plane therefore encloses the EP3 alone, which allows its three-fold permutation to be observed (later discussed in Figure~\ref{fig-around}). In the full parameter space of $\epsr$ and $\mur$, in contrast, each of these EP3s lies on a surface of EP2s, as a local description in the vicinity of the EP3s shows (see Appendix~\ref{app-magnetic}). Moreover, $\epsr,\mur \neq 1$ spheres host further EP3s under elaborate conditions contrasting the presented non-magnetic case, where the EP conditions decouple as shown. In the remainder of the main text, we return to non-magnetic spheres only.

\subsection{Quality Factors}

The roots of the Riccati-Hankel function, corresponding to the eigenfrequencies of the considered EPs, are evaluated as follows. Since $\xi_\ell(x)=xh_\ell^{(1)}(x)$, it shares the roots of the spherical Hankel function $h_\ell^{(1)}(x)$. After removing the common factor $e^{\ii x}/x^{\ell+1}$, $h_\ell^{(1)}(x)$ reduces to a degree-$\ell$ polynomial in $x$; for $\ell=2$ this polynomial is quadratic, so its complex roots are available in closed form ($z_{2, \xi} = \pm \sqrt{3}/2 - 3/2\ii$; see label in Figure~\ref{fig-locations}a), while for higher $\ell$ numerical methods yield the roots accurately.
The roots of the Riccati-Bessel function $\psi_\ell(z)$ are, by contrast, always real and have no closed-form expression for general $\ell$. Nonetheless, they can be evaluated to arbitrary precision.

As the dimensionless frequency at which the EP occurs is fixed by the Hankel roots $\zhankel$, the roots also fix the quality factor $Q$ as
\begin{equation}
Q = -\frac{1}{2}\frac{\Re\{\zhankel\}}{\Im\{\zhankel\}} \, .
\end{equation}
For small $\ell$, the quality factor is below one. These low quality factors make direct experimental observation of resonance trajectories (as demonstrated by Refs. \citep{dopplerDynamicallyEncirclingExceptional2016, xuTopologicalEnergyTransfer2016}) challenging, since the resonances decay before their evolution can be resolved in the time domain. However, the quality factor grows without bound for higher multipoles. As shown in Appendix~\ref{app-asymptotic-q}, the least-damped Hankel roots $\eta_1$ asymptotically obey
\begin{equation}
Q \simeq 0.311\,(\ell+1/2)^{2/3} \, , \qquad \Re\{\zhankel\} \approx \ell \, ,
\end{equation}
and the required loss tangent of the sphere is $\tan\delta \simeq 1/Q$, independent of the chosen Bessel root. A quality factor of $Q = 100$, for instance, is reached for $\ell \approx 5.8\times10^{3}$, i.e., a sphere radius of roughly 900 wavelengths.

\begin{figure*}[!htbp]
\centering
\includegraphics[width=1\linewidth]{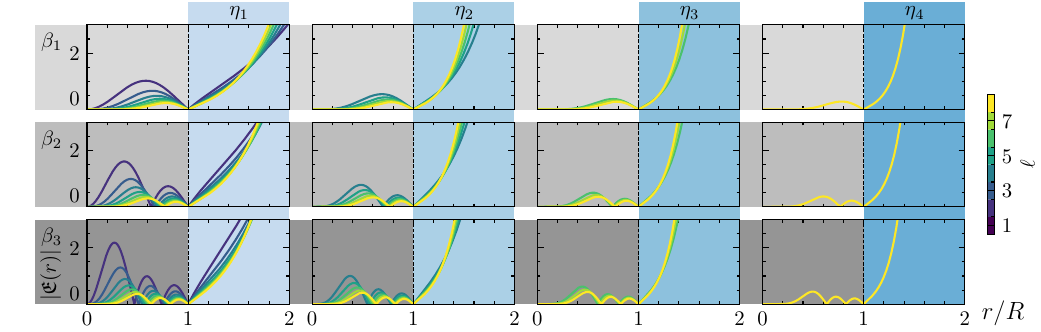}
\caption[]{Radial field distributions of the coalesced eigenfields. Due to the zero boundary matching, the fields inside and outside the sphere are exclusively coupled by the continuity of the magnetic field across the interface. Therefore, any combination of external and internal fields, i.e., Hankel and Bessel roots (see Figure~\ref{fig-locations}a and Figure~\ref{fig-locations}b, respectively), is permissible. The angular distribution follows an arbitrary superposition of VSHs $\mathbf{X}_{\ell m}(\theta,\varphi)$ (Sec. A.2.3 of Ref. \citep{rebholzlukasmariaChiralLightMatter2026}) with the corresponding $\ell$.}
\label{fig-profiles}
\end{figure*}

\subsection{Field Distributions}

Also the field distributions associated with the EP3s are analytically accessible considering Mie-scattering at complex frequencies. We express the fields in terms of vector spherical waves (VSWs), following the definitions of \texttt{treams} \citep{beutelTreamsTmatrixbasedScattering2024, rebholzlukasmariaChiralLightMatter2026}. Vector spherical waves solve the vector Helmholtz equation in a homogeneous medium and separate into radial functions $z_\ell^{(n)}(kr)$ and VSHs $\mathbf{X}_{\ell m}(\theta,\varphi) = (\ii\sqrt{\ell(\ell+1)})^{ -1} \hat{\mathbf{r}} \times \nabla Y_{\ell m}(\theta,\varphi)$, $\mathbf{V}_{\ell m}(\theta,\varphi)=\hat{\mathbf{r}} \times \mathbf{X}_{\ell m}(\theta,\varphi)$, and $\mathbf{W}_{\ell m}(\theta,\varphi)=\ii Y_{\ell m}(\theta,\varphi) \hat{\mathbf{r}}$ of degree $\ell$ and order $m$. The first two are tangential to spheres around the origin (i.e., transversal), whereas $\mathbf{W}_{\ell m}(\theta,\varphi)$ is normal to such spheres (i.e., longitudinal). Of the radial functions, the spherical Bessel functions ($z_\ell^{(1)}(z) = j_\ell(z)$) describe regular waves that remain finite at the origin and, therefore, represent incident and internal fields. The scattered field is instead expanded in spherical Hankel functions of the first kind ($z_\ell^{(3)}(z) = h_\ell^{(1)}(z)$), which describe outgoing waves and diverge at the origin. Together, the VSWs for a given (complex) wavenumber $k$ are given by (Eq. A.31 of Ref. \citep{rebholzlukasmariaChiralLightMatter2026})
\begin{equation}
\label{eq-vsw}
\begin{aligned}
\mathbf{M}^{(n)}_{\ell m}(\mathbf{r}, k) &= z_\ell^{(n)}(kr)\,\mathbf{X}_{\ell m}(\theta,\varphi) \, , \\
\mathbf{N}^{(n)}_{\ell m}(\mathbf{r}, k) &= \left[z_\ell^{(n)\prime}(kr) + \frac{z_\ell^{(n)}(kr)}{kr}\right]\mathbf{V}_{\ell m}(\theta,\varphi) \\
&\quad + \sqrt{\ell(\ell+1)}\,\frac{z_\ell^{(n)}(kr)}{kr}\,\mathbf{W}_{\ell m}(\theta,\varphi) \, .
\end{aligned}
\end{equation}
The electric field of a TE multipole is proportional to $\mathbf{M}^{(n)}_{\ell m}(\mathbf{r}, k)$. Because $\mathbf{M}^{(n)}_{\ell m}(\mathbf{r}, k)$ is constructed from the tangential VSH $\mathbf{X}_{\ell m}(\theta,\varphi)$, the electric field has no radial component.

For a sphere illuminated by $\mathbf{E}_\mathrm{inc}(\mathbf{r}, k) = \mathbf{M}^{(1)}_{\ell m}(\mathbf{r}, k)$, the resulting total electric field is (Sec. 4.4 of Ref. \citep{bohrenAbsorptionScatteringLight1998})
\begin{equation}
\label{eq-te-field}
\mathbf{E}(\mathbf{r}) = \begin{cases}
c_\ell(x)\, \mathbf{M}^{(1)}_{\ell m}(\mathbf{r}, \idx k) \, , & r<R \, , \\
\mathbf{M}^{(1)}_{\ell m}(\mathbf{r}, k) - b_\ell(x)\, \mathbf{M}^{(3)}_{\ell m}(\mathbf{r}, k) \, , & r>R \, .
\end{cases}
\end{equation}
The scattered field is weighted by the external Mie coefficient $b_\ell(x)$ of Eq. (\ref{eq-mie-b}) and the internal field by the internal Mie coefficient (Eq. 4.52 of Ref. \citep{bohrenAbsorptionScatteringLight1998}, recast in terms of Riccati-Bessel and -Hankel functions):
\begin{equation}
\label{eq-mie-c}
c_\ell(x)=\frac{\idx\bigl[\psi_\ell(x)\xi_\ell'(x)-\xi_\ell(x)\psi_\ell'(x)\bigr]}{\Db(x)}=\frac{\ii\idx}{\Db(x)} \, .
\end{equation}
Here, we used the Wronskian $\mathcal{W}\{\psi_\ell(z),\xi_\ell(z)\}=\ii$ (see Appendix~\ref{app-wronskian}) to simplify the expression. Both internal and external Mie coefficients of TE multipoles thus share the denominator $\Db(x)$ and differ only in their numerators.\footnote{The same holds for TM multipoles, with the corresponding $\Da(x)$.}
At resonance, the internal and scattered fields diverge simultaneously. The normalized resonant state field distribution scales with the square root of the residue \citep{fischbachPoleExpansionTMatrixBased2026, bothResonantStatesTheir2022}. Close to the EP3s of interest, where $\Db(x)$ has a third-order root, the residues diverge as $1/(x -\zhankel)^2$, with $x$ denoting the eigenfrequency of the perturbed resonance. The normalized resonant-state fields thus diverge as $1/(x -\zhankel)$. This divergence corresponds to a vanishing norm due to self-orthogonality, which is investigated in detail in Appendix~\ref{app-self-orthogonality}.

As a consequence, the field amplitudes cannot be fixed by the conventional resonant-state normalization \citep{muljarovBrillouinWignerPerturbationTheory2011, sauvanNormalizationOrthogonalityCompleteness2022}. Instead, we show the numerators of the Mie coefficients. Multiplying the field of Eq. (\ref{eq-te-field}) by the denominator and evaluating it at the EP defines the field
\begin{equation}
\label{eq-numerator-field}
\lim_{x\to \zhankel} \Db(x)\,\mathbf{E}(\mathbf{r}) =: \boldsymbol{\mathfrak{E}}(\mathbf{r}) = \mathfrak{E}(r)\,\mathbf{X}_{\ell m}(\theta,\varphi)\, .
\end{equation}
The corresponding magnetic field $\boldsymbol{\mathfrak{H}}(\mathbf{r})$ follows from Maxwell's curl equations (Eq. A.33 of Ref. \citep{rebholzlukasmariaChiralLightMatter2026}).

The radial profile $|\mathfrak{E}(r)|$ is shown in Figure~\ref{fig-profiles}, visualizing how any Hankel root (columns) can be combined with any Bessel root (rows). Columns further to the right correspond to Hankel roots with more negative imaginary parts, which are only supported for sufficiently high $\ell$.

\begin{figure*}[!htbp]
\centering
\includegraphics[width=1\linewidth]{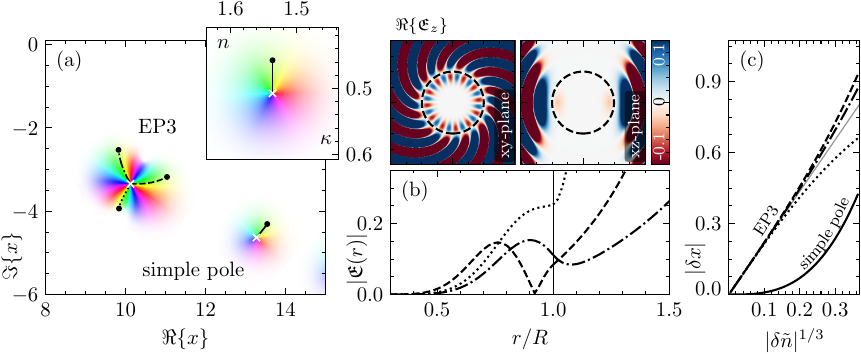}
\caption[]{Eigenfrequencies and radial field distributions of three resonances of a sphere with perturbed refractive index away from the EP3 ($\ell=12$, $m=12$, $\eta_1$, $\beta_1$). (a) Complex-plane pole locations $x(n,\kappa)$, color-coded by the displacement of $(n,\kappa)$ from the EP3 as shown in the color wheel legend (inset; hue: direction, saturation: distance from EP3). The marked curves highlight, as a guide to the eye, the trajectories traced by the three coalescing poles as $(n,\kappa)$ moves towards the EP3 along the black path shown in the inset, starting from the dot and ending at the cross. Crosses mark the unperturbed poles at the EP3 parameters. For comparison, the solid curve labeled \textit{simple pole} traces the shift of an ordinary, non-degenerate pole along the same path; it is visibly shorter than the trajectories leaving the EP3, reflecting the enhanced sensitivity at the EP3. (b) Radial field distribution $|\mathfrak{E}(r)|$ of the three split resonances at the dots in panel (a) (linestyles matching panel (a)). The top panels show the distribution of $\mathfrak{E}_z(\mathbf{r})$ at the EP3 in the equatorial ($xy$) and meridional ($xz$) planes, with the dashed circle marking the sphere boundary $r=R$. (c) Eigenfrequency displacement $|\delta x|$ versus the cube root of the index perturbation, $|\didx|^{1/3}$, along the black path of the inset in (a) for the three resonances emerging from the EP3 (linestyles matching panel (a)) and for the simple pole (solid), measured from the respective unperturbed pole. The gray line is the leading-order prediction of Eq. (\ref{eq-cube-root}), confirming the expected cube-root eigenfrequency splitting at a third-order EP, whereas the displacement of the simple pole grows only with the third power of $|\didx|^{1/3}$.}
\label{fig-around}
\end{figure*}

The coincidence of Bessel and Hankel roots underlying the non-magnetic EP3s leads to some remarkable consequences: The fields at the boundary vanish almost entirely with only the tangential magnetic field remaining. Equation (\ref{eq-vsw}) shows how only the tangential magnetic field scales with $z^{(n)\prime}_\ell(x)$ in addition to $z^{(n)}_\ell(x)$, which vanishes at the interface.
As a consequence, the amplitudes of the external and internal fields are linked only by the continuity of the tangential magnetic field:
\begin{equation}
\label{eq-continuity}
\ii\idx \,\psi_\ell'(\zbessel) = -\Nb(\zhankel)\,\xi_\ell'(\zhankel) \, .
\end{equation}


The node of the electric field at the interface further suggests a separation of the internal and external fields: At real frequencies, the real part of the complex Poynting vector $\mathbf{S} = \frac{1}{2}\mathbf{E} \times \mathbf{H}^*$ measures the time-averaged power flux density. The same expression evaluated for the EP3 numerator fields at the spherical interface yields $\frac{1}{2}\boldsymbol{\mathfrak{E}}(\mathbf{r}) \times \boldsymbol{\mathfrak{H}}^*(\mathbf{r})|_{r=R} = \mathbf{0}$ due to the vanishing electric field and finite magnetic field. Along similar lines, placing a spherical zero-thickness shell of perfect electric conductor at the interface would not affect the locally vanishing fields. The internal and external fields are effectively separated. For the magnetic boundary matching to remain valid as time evolves, the internal and external fields, however, have to oscillate and decay in unison. Such a co-evolution of internal and external fields is enabled by the choice $\idx = n + \ii \kappa = \zbessel/\zhankel$. Because all roots of the Riccati-Bessel functions are real-valued,
\begin{equation}
-\frac{\Re\{\zhankel\}}{\Im\{\zhankel\}} = \frac{n}{\kappa} = 2Q \, .
\end{equation}
That is, the dissipative decay inside the sphere due to material loss is exactly matched to the radiative decay outside the sphere, while they are decoupled by the node at the interface.


\section{Encircling the Exceptional Point}

To study the behavior in the vicinity of the EP3s, we numerically compute the eigenfrequencies close to a representative EP3 ($\ell=12$, $m=12$, $\eta_1$, $\beta_1$) using the AAA algorithm for rational approximation of the corresponding Mie coefficient \citep{nakatsukasaAAAAlgorithmRational2018, betzEfficientRationalApproximation2024a}. The results are displayed in Figure~\ref{fig-around}. Panel (a) shows the third-order pole at the EP3 unfolding into three simple poles as the parameters $(n,\kappa)$ are perturbed from the EP3 configuration. The eigenfrequencies $x(n,\kappa)$ vary continuously with $n$ and $\kappa$, and the three poles coalesce into a single pole of order three at the EP3. The real part of the $z$-component\footnote{The Cartesian coordinates $x$, $y$, and $z$ appear only in the field plots of Figure~\ref{fig-around}b and are not to be confused with the size parameter $x$ or the roots $\zhankel$ and $\zbessel$.} of the coalesced field is shown in the top row of panel (b). To characterize the three resonances coalescing at the EP3, we track the resonances starting from a lower $\kappa$ into the EP3. Their trajectories are indicated by the dashed, dotted, and dash-dotted lines. The radial field profiles at the start of the trajectories away from the EP3 are shown in Figure~\ref{fig-around}b. The radial profiles let us identify the coalescing resonances as (dashed) a resonance with a Bessel root located just inside the spherical interface, (dash-dotted) a resonance with a Bessel root slightly outside the sphere (the root is not visible in Figure~\ref{fig-around}b), and (dotted) a so-called \textit{external mode} \citep{dettmannInternalExternalResonances2009} dominated by the external field described by the spherical Hankel function. Such external modes have been previously discussed in a related work on EP2s in infinite dielectric cylinders \citep{yiNonHermitianDegeneraciesInternal2019}. Approaching the EP3, the assigned characteristics wash out, as the fields coalesce.

Near an EP3, the eigenfrequency shift scales as $\delta x = x - \zhankel \propto \didx^{1/3}=(\idx - \idx_\mathrm{EP3})^{1/3}$, where $\didx$ denotes the complex perturbation in the two-dimensional parameter space. Advancing $\arg(\didx)$ by $2\pi$ therefore only rotates $\arg(\delta x)$ by $2\pi/3$, cyclically permuting the three eigenfrequencies. This three-fold permutation, already illustrated in Figure~\ref{fig-intro}, requires three consecutive encirclements to recover the original assignment of poles to branches. The cube-root scaling follows from the perturbative expansion of $\Db(x)$ around the EP3 in Appendix~\ref{app-magnetic}. It is illustrated in Figure~\ref{fig-around}c, which shows the displacement $|\delta x|$ of each of the three resonances from the EP3 as $\kappa$ is reduced at fixed $n$, plotted against $|\didx|^{1/3}$. Close to the EP3, all three follow the common straight line (gray) predicted by Eq. (\ref{eq-cube-root}), demonstrating the expected $\didx^{1/3}$ scaling of the eigenfrequency splitting. In contrast, an ordinary simple pole subjected to the same perturbation shifts only linearly from its unperturbed position, $|\delta x| \propto |\didx|$, which appears as a cubic curve that remains well below the EP3 displacements for small perturbations.

\section{Effect of Dispersion}

So far, we have assumed a non-dispersive refractive index. Causality, however, requires any lossy material to be dispersive. Keeping $\mur=1$, a dispersive permittivity yields $\idx=\idx(x)$, and the pole condition becomes $\Db(x,\idx(x))=0$. Its total derivative reads
\begin{equation}
\frac{\mathrm{d}}{\mathrm{d}x}\Db(x,\idx(x)) = \partial_x \Db(x,\idx) + \idx'(x)\,\partial_{\idx} \Db(x,\idx) \, .
\end{equation}
To test whether the EP3s presented above survive, we retain the vanishing fields at the interface, $\psi_\ell(\idx x)=\xi_\ell(x)=0$, which continues to require $\idx(x=\zhankel)=\zbessel/\zhankel$. Under this condition, the first term of the total derivative vanishes, while
\begin{equation}
\partial_{\idx} \Db(x,\idx)|_{x=\zhankel} = \zhankel\,\psi_\ell'(\zbessel)\,\xi_\ell'(\zhankel) \neq 0 \, .
\end{equation}
Any non-zero dispersion $\idx'(x=\zhankel)\neq0$ therefore turns the third-order root into a simple one and eliminates the EP3. Along the same lines, the second derivative at the EP reduces to $[\idx''(x)\,\partial_{\idx} \Db(x,\idx)]_{x=\zhankel}$ if $\idx'(x=\zhankel)=0$. The EP3 at $x=\zhankel$ thus survives only if the dispersion is locally suppressed up to the second derivative.

Such a tailored dispersion is possible in principle. A permittivity composed of sufficiently many Lorentz oscillators provides enough degrees of freedom to set $\idx(x=\zhankel)=\zbessel/\zhankel$ and $\idx'(x=\zhankel)=\idx''(x=\zhankel)=0$ simultaneously, recovering an EP3. The oscillator parameters, however, must then be tuned to satisfy these additional constraints, increasing the parameter space to tune to an EP3. Note that the additional degrees of freedom of a dispersive permittivity may equally be tuned to reach EP3s without vanishing fields at the interface, which then do not require a locally flat dispersion. In either case, the reduced codimension of the non-dispersive case is lost. Along a similar line of thought, unlocking sufficient degrees of freedom in the material dispersion would in principle allow realizing EPs of arbitrary order starting from any resonance.

\section{Conclusion}

We have shown that in non-dispersive homogeneous spheres, EPs can be located analytically as higher-order poles of the Mie coefficients, including expressions for the eigenfrequencies and the coalescing eigenfields. For non-magnetic spheres, the TE resonances exclusively form isolated EP3s, which are reached by tuning the complex refractive index to $\idx$. The real and imaginary parts of $\idx$ present two real parameters rather than the four real parameters generically required to reach an EP3. At these EP3s the electric field vanishes at the interface, and the dissipative decay inside the sphere exactly matches the radiative decay outside. Material dispersion generally lifts the EP3. However, the coalescence can be restored by tuning sufficiently many Lorentz oscillators. By duality, the same findings hold in TM polarization for spheres with unit relative permittivity ($\epsr=1$). The presented mechanism applies to infinite dielectric cylinders and acoustic spheres with matched densities, suggesting that two-parameter EP3s are a broader feature of highly symmetric wave systems, despite exhibiting none of the symmetries or similarities conventionally associated with a reduction in EP codimension \citep{montagEssentialImplicationsSimilarities2024}. Instead, the reduction arises from a fine-tuning of the system parameters. Of the four real parameters contained in the permittivity and permeability, fixing $\mur=1$ removes two. Within this non-magnetic plane, every higher-order pole of the TE Mie coefficient is automatically of third order, and the resulting EP3s are isolated, enabling the demonstrated three-fold permutation.

\section{Author Contributions}

J.D.F. serendipitously discovered the EP3s in search of a simple system that hosts EP2s, a search in which F.B. and J.K. were the main discussion partners. J.D.F. carried out the derivations and numerical calculations, prepared the figures, and wrote the manuscript. The explanation of the reduced codimension was collaboratively developed by J.T.G., A.M., and J.D.F., inspired by the observations of J.K. and J.W., who had noticed the balance of material and radiative decay.
All authors discussed the results and contributed to the final manuscript.


\section{Data Availability}

The code to reproduce all results and figures of this work is openly available on Zenodo \citep{fischbachSourceCodeSimulation2026} and at \href{https://github.com/tfp-photonics/exceptional-mie-scattering}{https://github.com/tfp-photonics/exceptional-mie-scattering}.

\section{Use of Generative AI}

After the discovery of the EP3s, ChatGPT 5.4 suggested simplifying the derivatives of the Mie coefficients via the Riccati-Bessel equation and the use of the Wronskian. The same model was used to generate large parts of the derivations in the appendices. Claude Opus 5.5 found the EP3 of a magnetic sphere given as an example in Appendix~\ref{app-magnetic}. J.D.F. later tried to identify symmetry reasons of the reduced codimension in conversations with Claude Opus 5.5 and ChatGPT (up to Sol 6.1). These conversations were not conclusive. J.D.F. used Claude Code with Claude Opus 5.5 to refine and extend handwritten Python plotting scripts to generate the figures presented in this manuscript. All code, numerical outputs, and physical interpretations were independently validated by the authors, and the authors take full responsibility for any errors.

\appendix
\section{Cylindrical Mie Coefficients}\label{app-cylinder}

For infinite cylinders under perpendicular incidence, the TE Mie coefficient is given by Eq. 8.30 of Ref. \citep{bohrenAbsorptionScatteringLight1998}:
\begin{equation}
\label{eq-mie-b-cyl}
B_m(x) = \frac{J_m(\idx x)J_m'(x) - \idx J_m(x)J_m'(\idx x)}
{J_m(\idx x)\Hmp(x) - \idx \Hm(x)J_m'(\idx x)} \, .
\end{equation}
Here, $x = k R$ and $\idx$ are defined as for the sphere, with $R$ now being the radius of the cylinder. $J_m(z)$ and $\Hm(z)$ are the Bessel and Hankel functions of the first kind of order $m$, the azimuthal quantum number. Beyond infinite cylinders, this model is frequently used to describe disk-like cavities within the effective index approximation, where the refractive index of the cylinder is replaced by the effective index of the slab mode guided in the disk.

As for the sphere, higher-order poles occur at higher-order roots of the denominator. We once again consider the denominator of the TE coefficient $B_m(x)$:
\begin{equation}
\Dmb(x) = J_m(\idx x)\Hmp(x) - \idx \Hm(x)J_m'(\idx x) \, .
\end{equation}
To evaluate its derivatives we need Bessel's equation (Eq. 9.1.1 of Ref. \citep{abramowitz1964}), which both $J_m(z)$ and $\Hm(z)$ solve:
\begin{equation}
u''(z)+\frac{1}{z}u'(z)+\left(1-\frac{m^2}{z^2}\right)u(z)=0 \, .
\end{equation}
With that we are equipped to differentiate $\Dmb(x)$:
\begin{equation}
\begin{aligned}
\Dmbp(x) = & \; \idx J_m'(\idx x)\Hmp(x) + J_m(\idx x)\,\Hmpp(x) \\ & \; -\idx J_m'(\idx x)\Hmp(x) - \idx^2 \Hm(x)\,J_m''(\idx x) \\ = & \; J_m(\idx x)\,\Hmpp(x) - \idx^2 \Hm(x)\,J_m''(\idx x) \, .
\end{aligned}
\end{equation}
Substituting the Bessel equation, the terms containing first derivatives combine into $\Dmb(x)$ itself:
\begin{equation}
\begin{aligned}
\Dmbp(x) =& -\frac{1}{x}\bigl[J_m(\idx x)\Hmp(x) - \idx \Hm(x)J_m'(\idx x)\bigr] \\ & + \Hm(x)J_m(\idx x)\Bigl[\idx^2-\frac{m^2}{x^2}-1+\frac{m^2}{x^2}\Bigr] \\
=& (\idx^2-1)\,\Hm(x)\,J_m(\idx x) - \frac{1}{x}\Dmb(x) \, .
\end{aligned}
\end{equation}

A given root of $\Dmb(x)$ is of higher order if and only if $\Dmbp(x)=0$. Due to $\Dmb(x)=0$, the condition on $\Dmbp(x)$ reduces to the same structure as in the spherical case, which, assuming $\idx^2\neq 1$, implies
\begin{equation}
J_m(\idx x)=0
\quad\textbf{or}\quad
\Hm(x)=0 \, .
\end{equation}
Inserting either of them into $\Dmb(x)=0$ forces the other one as well, since the derivative of a non-trivial root does not vanish:
\begin{equation}
\label{eq-both-cyl}
J_m(\idx x)=0
\quad\textbf{and}\quad
\Hm(x)=0 \, .
\end{equation}

The second derivative follows from differentiating $\Dmbp(x)$ once more:
\begin{equation}
\begin{aligned}
\Dmbpp(&x) \\ &= (\idx^2-1)\bigl[\Hmp(x)J_m(\idx x)+\idx \Hm(x)J_m'(\idx x)\bigr]\\ &- \frac{1}{x}\Dmbp(x) + \frac{1}{x^2}\Dmb(x) \, .
\end{aligned}
\end{equation}
Once again, because the lower derivatives are forced to zero and Eq. (\ref{eq-both-cyl}) holds, $\Dmbpp(x)$ takes the same structure as in the spherical case and all its terms vanish. Therefore, the EP is at least of order 3. Differentiating once more, all terms proportional to $\Dmb(x)$, $\Dmbp(x)$, $\Dmbpp(x)$, $J_m(\idx x)$, or $\Hm(x)$ vanish at the EP, leaving
\begin{equation}
\Dmbppp(x) = 2\idx(\idx^2-1)\,\Hmp(x)\,J_m'(\idx x) \neq 0 \, ,
\end{equation}
since the non-trivial roots of $J_m(z)$ and $\Hm(z)$ are simple. As for the sphere, the EP is thus exactly of order 3. In summary, the same mechanism as introduced for the spheres also holds for infinitely extended cylinders.

\section{Acoustic Mie Coefficients}\label{app-acoustic}

For a sphere of radius $R$ with sound speed $c_\mathrm{s}$ and density $\rho_\mathrm{s}$ in an embedding with $c_\mathrm{b}$ and $\rho_\mathrm{b}$, the pressure Mie coefficients are given by Eq. C1 of Ref. \citep{ustimenkoLatticeinducedSoundTrapping2026}, which is written there for the diameter $2R$. With $x=\omega R/c_\mathrm{b}$, $\idx=c_\mathrm{b}/c_\mathrm{s}$, and $\varrho=\rho_\mathrm{b}/\rho_\mathrm{s}$ they read
\begin{equation}
\label{eq-mie-ac}
a_\ell^{(\mathrm{ac})}(x) = \frac{\idx\varrho\, j_\ell'(\idx x)j_\ell(x) - j_\ell(\idx x)j_\ell'(x)}
{j_\ell(\idx x)h_\ell^{(1)\prime}(x) - \idx\varrho\, j_\ell'(\idx x)h_\ell^{(1)}(x)} \, .
\end{equation}
For matched densities, $\varrho=1$, this is the TE coefficient of Eq. (\ref{eq-mie-b}) with $\mur=1$ up to a sign. That is, $a_\ell^{(\mathrm{ac})}|_{\varrho=1}= -b_\ell^{(\mathrm{em})}|_{\mur=1}$. The acoustic coefficient thus shares the electromagnetic pole structure discussed in the main text, including the EP3 at $h_\ell^{(1)}(\zhankel)=j_\ell(\idx \zhankel)=0$, i.e., $\idx=\zbessel/\zhankel$.

\section{Magnetic Spheres}\label{app-magnetic}

Here, we lift the restriction $\mur=1$ of the main text and treat $\epsr$ and $\mur$ as independent complex parameters. To this end, we expand the denominator of Eq. (\ref{eq-mie-b}),
\begin{equation}
\label{eq-den-b-mu}
\Db(x,\epsr,\mur)=\mur\psi_\ell(\idx x)\xi_\ell'(x)-\idx\xi_\ell(x)\psi_\ell'(\idx x) \, ,
\end{equation}
with $\idx=\sqrt{\epsr}\sqrt{\mur}$, around a non-magnetic EP3 at $x=\zhankel$, $\epsr=\idx_\mathrm{EP3}^2$, and $\mur=1$, where $\idx_\mathrm{EP3}=\zbessel/\zhankel$. We denote the deviations from the EP3 by
\begin{equation}
\delta x = x-\zhankel \, , \quad \delta\varepsilon = \epsr-\idx_\mathrm{EP3}^2 \, , \quad \delta\mu = \mur-1 \, ,
\end{equation}
and derivatives with respect to $\epsr$ and $\mur$ by $\partial_\varepsilon$ and $\partial_\mu$. In the following, all derivatives of $\Db$ are evaluated at the EP3, where $\Db=\partial_x\Db=\partial_x^2\Db=0$. Moreover, $\partial_x\Db=(\epsr -1)\,\xi_\ell(x)\,\psi_\ell(\idx x)$ for $\mur=1$ (Eq. (\ref{eq-den-d-b})), such that, due to $\xi_\ell(\zhankel)=0$, also $\partial_\varepsilon^k\partial_x\Db=0$ for all $k$. Expanding $\Db$ to third order in $\delta x$ and to leading order in $\delta\varepsilon$ and $\delta\mu$ thus gives
\begin{equation}
\begin{aligned}
\Db \simeq{}& \tfrac{1}{6}\partial_x^3\Db\,\delta x^3 + \tfrac{1}{2}\bigl(\partial_\varepsilon\partial_x^2\Db\,\delta\varepsilon+\partial_\mu\partial_x^2\Db\,\delta\mu\bigr)\delta x^2 \\
&+ \partial_\mu\partial_x\Db\,\delta\mu\,\delta x + \partial_\varepsilon\Db\,\delta\varepsilon+\partial_\mu\Db\,\delta\mu \, .
\end{aligned}
\end{equation}
The shift $\delta y=\delta x+(\partial_\varepsilon\partial_x^2\Db\,\delta\varepsilon+\partial_\mu\partial_x^2\Db\,\delta\mu)/\partial_x^3\Db$ removes the quadratic term and yields the depressed cubic
\begin{equation}
\label{eq-cubic}
\delta y^3+3p\,\delta y-2q=0 \, ,
\end{equation}
with
\begin{equation}
\begin{aligned}
p &= \frac{2\,\partial_\mu\partial_x\Db}{\partial_x^3\Db}\,\delta\mu \, , \\
q &= -\frac{3\,\partial_\varepsilon\Db}{\partial_x^3\Db}\,\delta\varepsilon-\frac{3\,\partial_\mu\Db}{\partial_x^3\Db}\,\delta\mu \, .
\end{aligned}
\end{equation}
The required derivatives read:
\begin{equation}
\begin{aligned}
\partial_x^3\Db &= 2\idx_\mathrm{EP3}(\idx_\mathrm{EP3}^2-1)\,\xi_\ell'(\zhankel)\,\psi_\ell'(\zbessel)\, , \\
\partial_\mu\partial_x\Db &= \idx_\mathrm{EP3}\,\xi_\ell'(\zhankel)\,\psi_\ell'(\zbessel)\, , \\
\partial_\varepsilon\Db &= \frac{\zhankel}{2\idx_\mathrm{EP3}}\,\xi_\ell'(\zhankel)\,\psi_\ell'(\zbessel)\, , \\
\partial_\mu\Db &= \frac{\idx_\mathrm{EP3}\zhankel}{2}\,\xi_\ell'(\zhankel)\,\psi_\ell'(\zbessel)\, .
\end{aligned}
\end{equation}
Inserting them into the coefficients of Eq. (\ref{eq-cubic}), the non-vanishing factor $\xi_\ell'(\zhankel)\,\psi_\ell'(\zbessel)$ cancels and
\begin{equation}
\label{eq-cubic-coeffs}
\begin{aligned}
p &= \frac{\delta\mu}{\idx_\mathrm{EP3}^2-1} \, , \\
q &= -\frac{3\zhankel}{4(\idx_\mathrm{EP3}^2-1)}\left(\delta\mu+\frac{\delta\varepsilon}{\idx_\mathrm{EP3}^2}\right) \, .
\end{aligned}
\end{equation}
To first order, $\delta\mu+\delta\varepsilon/\idx_\mathrm{EP3}^2\simeq2\didx/\idx_\mathrm{EP3}$ with $\didx=\idx -\idx_\mathrm{EP3}$. Hence, $q$ depends on the perturbation only through the refractive index change, whereas $p$ is set by the permeability change alone.

The three roots of Eq. (\ref{eq-cubic}) are the perturbed eigenfrequencies. Two of them coincide, i.e., an EP2 forms, if and only if the discriminant of the cubic vanishes \citep{montagSymmetryinducedHigherorderExceptional2024}:
\begin{equation}
\label{eq-ep2}
p^3+q^2=0 \, .
\end{equation}
For non-magnetic spheres, $\delta\mu=0$ and thus $p=0$, such that Eq. (\ref{eq-cubic}) reduces to $\delta y^3=2q$. To leading order, $\delta x\simeq\delta y$, since the shift between them introduced above Eq. (\ref{eq-cubic}) is linear in $\delta\varepsilon$, and the eigenfrequencies split as
\begin{equation}
\label{eq-cube-root}
\delta x^3 \simeq -\frac{3\zhankel}{\idx_\mathrm{EP3}(\idx_\mathrm{EP3}^2-1)}\,\didx \, ,
\end{equation}
which is the cube-root splitting illustrated in Figure~\ref{fig-around}c. Furthermore, for $p=0$, Eq. (\ref{eq-ep2}) requires $q=0$, i.e., $\didx=0$, which is the EP3 itself. The EP3 is thus isolated in the non-magnetic parameter plane, in agreement with the argument of Section~\ref{sec-ep3}. For $\delta\mu\neq0$, in contrast, Eq. (\ref{eq-ep2}) is a single complex condition on the four real parameters contained in $(\delta\varepsilon,\delta\mu)$. It defines a two-dimensional surface of EP2s that contains the EP3, as is generic for an EP3 in a four-dimensional parameter space.

Conventional symmetries would constrain the coefficients of Eq. (\ref{eq-cubic}) \citep{sayyadRealizingExceptionalPoints2022, montagSymmetryinducedHigherorderExceptional2024}: $\mathcal{PT}$ symmetry or pseudo-Hermiticity forces $p,q\in\mathbb{R}$, anti-$\mathcal{PT}$ or chiral symmetry forces $p,\ii q\in\mathbb{R}$, and $\mathcal{CP}$ or sublattice symmetry forces $q=0$. Here, $p$ and $q$ are not constrained in this way. In the presence of such a symmetry, or a similarity \citep{montagEssentialImplicationsSimilarities2024}, an EP3 in a two-dimensional parameter plane would be attached to lines of EP2s, such that any loop around it crosses EP2s. The non-magnetic EP3s instead owe their reduced codimension to the fine-tuning $\mur=1$, within which they are isolated.

Away from $\mur=1$, further EP3s exist. In the full parameter space, $\Db=\partial_x\Db=\partial_x^2\Db=0$ are three complex equations for the three complex unknowns $x$, $\epsr$, and $\mur$, which generically admit isolated solutions. At these EP3s, neither $\psi_\ell(\idx x)$ nor $\xi_\ell(x)$ vanishes, so that, unlike for $\mur=1$, the conditions do not separate. We are not aware of analytical expressions for these EP3s, but they can be found numerically. For $\ell=3$, for example, an EP3 occurs at $x\approx1.395 -3.131\ii$ for $\epsr\approx3.272+3.026\ii$ and $\mur\approx1.064+1.957\ii$. There, $\Db$ and its first two derivatives with respect to $x$ vanish, while its third derivative and the numerator $\Nb$ do not. By duality, the TM coefficient $a_3(x)$ has an EP3 at the same size parameter for exchanged $\epsr$ and $\mur$.

\section{Asymptotic Quality Factor}\label{app-asymptotic-q}

Since $\xi_\ell(z) = \sqrt{\pi z/2}\,H_\Lambda^{(1)}(z)$ with $\Lambda = \ell + 1/2$ (Eq. 10.47.5 of Ref. \citep{DLMF}), the Hankel roots $\zhankel$ are the roots of $H_\Lambda^{(1)}(z)$. For large $\Lambda$, the least-damped roots ($\eta_1$) lie near the turning point $z = \Lambda$, where, to leading order in $\Lambda^{ -2/3}$ (neglecting the $\mathrm{Ai}'$ term of Eq. 10.19.9 of Ref. \citep{DLMF}),
\begin{equation}
H_\Lambda^{(1)}(\Lambda + \tau\,\Lambda^{1/3}) \simeq \frac{2^{4/3}}{\Lambda^{1/3}}\,e^{-\pi\ii/3}\,\mathrm{Ai}\bigl(e^{-\pi\ii/3}\,2^{1/3}\tau\bigr) \, .
\end{equation}
The Airy function vanishes only on the negative real axis, with the first root at $a_1 \approx -2.338$. Setting $e^{ -\pi\ii/3}\,2^{1/3}\tau = a_1$ gives $\tau = 2^{ -1/3}|a_1|\,e^{ -2\pi\ii/3}$ and thus
\begin{equation}
\zhankel \simeq \Lambda + 2^{-1/3}|a_1|\,e^{-2\pi\ii/3}\,\Lambda^{1/3} \, ,
\end{equation}
i.e., $\Re\{\zhankel\} \simeq \Lambda - 0.93\,\Lambda^{1/3} \approx \ell$ and $\Im\{\zhankel\} \simeq -1.61\,\Lambda^{1/3}$. The quality factor $Q = -\Re\{\zhankel\}/(2\Im\{\zhankel\})$ thus grows
\begin{equation}
Q \simeq 0.311\,\Lambda^{2/3} \, ,
\end{equation}
which deviates by about $2\,\%$ from the exact roots at $\ell = 80$. For $Q = 100$, this requires $\ell \approx 5.8\times10^{3}$, i.e., a sphere radius of $R \approx 915\,\lambda$.

Since $\zbessel$ is real, $\idx = \zbessel/\zhankel$ has the phase $\arg\idx = -\arg\zhankel = \arctan[1/(2Q)]$. The loss tangent of $\varepsilon = \idx^2$ is therefore
\begin{equation}
\tan\delta = \tan(2\arg\idx) \simeq 1/Q \, ,
\end{equation}
independent of the chosen Bessel root, which in turn only sets $|\idx|$.

\section{Wronskian of Riccati-Bessel and -Hankel Functions}\label{app-wronskian}

Starting from the Wronskian of the spherical Bessel functions (Eq. 10.50.1 of Ref. \citep{DLMF}):
\begin{equation}
\mathcal{W}\{j_\ell(z),y_\ell(z)\}
=j_\ell(z)y_\ell'(z)-j_\ell'(z)y_\ell(z)
=\frac{1}{z^2} \, .
\end{equation}
Using the linearity of Wronskians and the definition of the spherical Hankel functions $h_\ell^{(1)}(z)=j_\ell(z)+\ii y_\ell(z)$, one finds:
\begin{equation}
\mathcal{W}\{j_\ell(z),h_\ell^{(1)}(z)\}
=\ii\,\mathcal{W}\{j_\ell(z),y_\ell(z)\}
=\frac{\ii}{z^2} \, .
\end{equation}

For the Riccati-Bessel and Riccati-Hankel functions $\psi_\ell(z)=zj_\ell(z)$ and $\xi_\ell(z)=zh_\ell^{(1)}(z)$, this translates to
\begin{equation}
\begin{aligned}
\mathcal{W}\{\psi_\ell(z),\xi_\ell(z)\} &= \psi_\ell(z)\xi_\ell'(z)-\psi_\ell'(z)\xi_\ell(z) \\
&= z^2\bigl[j_\ell(z)h_\ell^{(1)\prime}(z)-j_\ell'(z)h_\ell^{(1)}(z)\bigr] \\
&= \ii\, .
\end{aligned}
\end{equation}

\section{Self-Orthogonality at the EP}\label{app-self-orthogonality}

For non-magnetic systems with a non-dispersive scalar permittivity $\varepsilon$, the norm of an eigenfield $\mathbf{E}$ with eigenvalue $k$ can be expressed through a volume integral over a sphere $V_\mathrm{s}$ enclosing the scatterer and a surface integral over its boundary $S_\mathrm{s}$ (Eq. 6 of Ref. \citep{doostResonantstateExpansionApplied2014}, up to a factor of two for consistency with Ref. \citep{muljarovResonantstateExpansionOpen2018}). Choosing $S_\mathrm{s}$ as the sphere $r=R^+$, the norm reads

\begin{equation}
\label{eq-norm-electric}
\begin{aligned}
\mathcal{N}[\mathbf{E}]
={}&
2\int_{V_\mathrm{s}}\varepsilon\,
\mathbf{E}\cdot\mathbf{E}\,\mathrm{d}^3r
\\
&+
\frac{1}{k^2}
\oint_{S_\mathrm{s}}
\left[
\mathbf{E}\cdot\partial_r\!\left(r\partial_r\mathbf{E}\right)
-
r\,\partial_r\mathbf{E}\cdot\partial_r\mathbf{E}
\right]\mathrm{d}S \, .
\end{aligned}
\end{equation}

An arbitrary eigenfield in the degenerate $m= -\ell,...,\ell$ subspace can be written as

\begin{equation}
\mathbf{E}(\mathbf{r})
=
f(r)\sum_{m=-\ell}^{\ell}c_m\mathbf{X}_{\ell m}(\theta,\varphi) \, .
\end{equation}

Using the orthogonality of complex VSHs \citep{rebholzlukasmariaChiralLightMatter2026}, the norm separates into angular and radial factors,

\begin{equation}
\label{eq-norm-separated}
\begin{aligned}
\mathcal{N}[\mathbf{E}]
={}&
\mathcal{A}
\left(\mathcal{I}_{\mathrm V}+\mathcal{I}_{\mathrm S}\right) \, ,
\\
\mathcal{A} ={}& -
\sum_{m=-\ell}^{\ell}
(-1)^{m}c_mc_{-m} \, , \\
\mathcal{I}_{\mathrm V}
={}&
2\int_0^R\varepsilon f^2(r)r^2\,\mathrm{d}r \, ,
\\
\mathcal{I}_{\mathrm S}
={}&
\frac{R^2}{k^2}
\left[
f(r)\,\partial_r(r\partial_r f(r))
-
R(\partial_r f(r))^2
\right]_{R^+} \, .
\end{aligned}
\end{equation}
As in the main text, the residue-based normalization is not applicable at the EP3, and we instead use the numerator field of Eq. (\ref{eq-numerator-field}). Its radial dependence is
\begin{equation}
f(r)
=
\begin{cases}
\ii\idx\,j_\ell(\idx kr) \, , & r<R \, ,\\[1mm]
-\Nb(\zhankel)\,h_\ell^{(1)}(kr) \, , & r>R \, .
\end{cases}
\end{equation}
Since $f(R^+)=0$, the surface contribution reduces to

\begin{equation}
\label{eq-norm-surface}
\mathcal{I}_{\mathrm S}
=
-\frac{R^3}{k^2}
\left[\partial_r f(R^+)\right]^2
=
-\frac{R^3}{\zhankel^2}
\left[
\Nb(\zhankel)\,\xi_\ell'(\zhankel)
\right]^2 \, .
\end{equation}
Due to the Bessel root at the boundary, we can apply the orthogonality of spherical Bessel functions (Eq. 11.169 of Ref. \citep{arfkenMathematicalMethodsPhysicists2011}) to evaluate the volume contribution. Further, using the relation \citep{rebholzlukasmariaChiralLightMatter2026}
\begin{equation}
j_\ell^\prime(\zbessel)
=
j_{\ell-1}(\zbessel)
-
\frac{\ell+1}{\zbessel}j_\ell(\zbessel) = j_{\ell-1}(\zbessel) \, ,
\end{equation}
and from the definition of the Riccati-Bessel functions
\begin{equation}
\psi_\ell'(\zbessel)
=
\zbessel j_\ell'(\zbessel) + \psi_\ell(\zbessel)/\zbessel = \zbessel j_\ell'(\zbessel) \, ,
\end{equation}
one obtains
\begin{equation}
\label{eq-norm-volume}
\mathcal{I}_{\mathrm V}=
2\idx^2(\ii\idx)^2
\int_0^R
r^2j_\ell^2(\idx kr)\,\mathrm{d}r
=
\frac{R^3}{\zhankel^2}
\left[
\ii\idx\psi_\ell'(\zbessel)
\right]^2 \, .
\end{equation}
Substitution into Eq. (\ref{eq-norm-separated}) yields
\begin{equation}
\begin{aligned}
\mathcal{N}[\mathbf{E}]
={}&
\mathcal{A}
\frac{R^3}{\zhankel^2}
\left[
\big[
\ii\idx\psi_\ell'(\zbessel)
\big]^2
-
\big[
\Nb(\zhankel)\,\xi_\ell'(\zhankel)
\big]^2
\right] \, .
\end{aligned}
\end{equation}
With the continuity of the tangential magnetic field, Eq. (\ref{eq-continuity}), the volume and surface contributions cancel exactly, independent of the coefficients $c_m$ and thus for every eigenfield in the degenerate $m= -\ell,...,\ell$ subspace:

\begin{equation}
\mathcal{N}[\mathbf{E}]=0 \, .
\end{equation}

That is, the norm vanishes, as the coalescing eigenfields become self-orthogonal leading to the divergence of the normalized eigenfields.\begin{acknowledgments}
J.D.F. acknowledges support from the Karlsruhe School of Optics and Photonics (KSOP). J.D.F. and C.R. acknowledge financial support by the Helmholtz Association in the framework of the innovation platform ``Solar TAP''. F.B. and S.B. acknowledge funding by the Deutsche Forschungsgemeinschaft under Germany's Excellence Strategy -- The Berlin Mathematics Research Center MATH+ (EXC-2046/2, project ID: 390685689) and by the Bundesministerium für Forschung, Technologie und Raumfahrt (BMFTR Forschungscampus MODAL, Project-ID 05M20ZBM). J.T.G. and A.M. acknowledge funding from the Max Planck Society Lise Meitner Excellence Program 2.0.
\end{acknowledgments}
\bibliography{main.bib}
\end{document}